\documentclass[11pt,a4paper]{article}

\usepackage[utf8]{inputenc}
\usepackage[T1]{fontenc}
\usepackage{lmodern}
\usepackage[margin=25mm]{geometry} % 余白設定
\usepackage{amsmath,amssymb,amsfonts} % 数式
\usepackage{graphicx} % 画像挿入
\usepackage{booktabs} % きれいな表
\usepackage{xcolor}
\usepackage{hyperref} % ハイパーリンク
\usepackage{amsthm}
\theoremstyle{definition}
\newtheorem*{definition*}{Definition}
\newtheorem{theorem}{Theorem}
\newtheorem{lemma}{Lemma} 
\newtheorem{method}{Method}
\usepackage{enumitem}

\hypersetup{
    colorlinks=true,
    linkcolor=blue,
    citecolor=blue,
    urlcolor=blue
}

\title{\textbf{On the Nonexistence of Candidate Comparison Methods for Minimum Solutions of the Counterfeit Coin Problems}}
\author{
  Takehiro Tokuda\thanks{Tokyo Institute of Technology \texttt{}} \and
  Yoshimichi Watanabe\thanks{University of Yamanashi\texttt{}}
}
\date{} % 日付を消したい場合は \date{} にする

\begin{document}

\maketitle

\begin{abstract}
We present an integer inequality approach to the proof of the nonexistence of candidate comparison methods for minimum solutions of the counterfeit coin problems. We characterize each weighing of minimum solutions using integer inequalities. We also give a method for deriving general minimum solutions as well as one-third type of minimum solutions.
\end{abstract}

\section{Introduction}\label{Intro}

We present an integer inequality approach to the proof of the nonexistence of candidate comparison methods for minimum solutions of the counterfeit coin problems. We characterize each weighing of minimum solutions using integer inequalities. We also give a method for deriving general minimum solutions as well as one-third type of minimum solutions.

The counterfeit coin problem of $n$ coins ($n\ge 3$) using a balance scale, denoted by P[$n$], is to identify one counterfeit coin and its type, heavy or light, among $n$ coins, where $n-1$ coins are genuine coins of the same weight and one coin is heavier or lighter than genuine coins, using the minimum number of weighings, which we call minimum solutions.

Dyson \cite{Dyson1946} and Born \cite{Born2003} gave construction methods of placement lists of minimum solutions for n coins ($n\ge 3$) based on the following idea. One unclassified coin is one heavy coin candidate and also one light coin candidate. All $n$ heavy coin candidates and $n$ light coin candidates must have different weighing results so that we can identify the counterfeit coin and its type.

For example in P[$12$], here [$x, y, z$] stands for placement of $x$ coins on the left side, $y$ coins on the right side, and $z$ coins on the outside, they use the placement [$4, 4, 4$] three times. After the first weighing, we know that, if non-balanced, then the down side coins are heavy coin candidates, the up side coins are light coin candidates, and the outside coins are identified genuine coins, and, if balanced, then the left and right side coins are identified genuine coins, and the outside coins are unclassified coins. In the second and third weighings, identified genuine coins are placed repeatedly until the final decision.

Reduction of the use of redundant identified genuine coins was made by Manvel \cite{Manvel1977} based on the idea of the ternary search method of the single known type counterfeit coin.
Manvel method uses one or more identified genuine coins and candidate comparisons with one restriction of placing equal numbers of heavy coin candidates and equal numbers of light coin candidates on the left and right sides.
The placement [$a+b, a+b, a+b$], for $a$ heavy coin candidates and $b$ light coin candidates,
can reduce the number of candidates from $3(a+b)$ to $a+b$.

These observations raise the question of whether the minimum solutions of the counterfeit coin problems can be constructed using only candidate comparisons.
In this note we show minimum solutions cannot be constructed by candidate comparison methods without using any identified genuine coin.
We present integer inequalities characterizing each weighing of minimum solutions and show that no integer solutions exist for candidate comparison methods without using any identified genuine coin.
Then we also show a method for deriving general minimum solutions as well as one-third type of minimum solutions.
For example in P[$6$], the above three methods all use the placement [$2, 2, 2$] for the first weighing. They only offer one-third type of minimum solutions. Actually all the possible placements [$1, 1, 4$], [$2, 2, 2$], and [$3, 3, 0$] are the first weighings of minimum solutions of P[$6$] using $3$ weighings. Notice that minimum solutions may use one or more identified genuine coins to reduce the number of candidates, if available.

\section{Minimum solutions}\label{MinimumSolutions}

We characterize minimum solutions of P[$n$] using integer inequalities.

\begin{lemma}\label{lem1}
For any weighing in solutions of P[$n$], the number of candidates before the weighing is equal to the sum of the numbers of candidates of all the three results after the weighing.
\end{lemma}

\begin{proof}
A general weighing in P[$n$], for $a$ unclassified coins, $b$ heavy coin candidates, $c$ light coin candidates, and $d$ identified genuine coins, has placements [$a_1, a_2, a_3$], [$b_1, b_2, b_3$], [$c_1, c_2, c_3$], and [$d_1, d_2, d_3$] such that nonnegative integer partitions $n=a+b+c+d$, $a=a_1+a_2+a_3$, $b=b_1+b_2+b_3$, $c=c_1+c_2+c_3$, $d=d_1+d_2+d_3$, and $a_1+b_1+c_1+d_1=a_2+b_2+c_2+d_2 > 0$. After the weighing, if left down, then we have $0$ unclassified coins, $a_1+b_1$ heavy coin candidates, $a_2+c_2$ light coin candidates, and $b_2+c_1+a_3+b_3+c_3+d$ identified genuine coins.
If right down, then we have $0$ unclassified coins, $a_2+b_2$ heavy coin candidates, $a_1+c_1$ light coin candidates, and $b_1+c_2+a_3+b_3+c_3+d$ identified genuine coins.
If balanced, then we have $a_3$ unclassified coins, $b_3$ heavy coin candidates, $c_3$ light coin candidates, and $a_1+a_2+b_1+b_2+c_1+c_2+d$ identified genuine coins.
Before the weighing the number of candidates is $2a+b+c$.
After the weighing, the sum of the numbers of candidates of the three results is $(a_1+b_1)+(a_2+c_2)+(a_2+b_2)+(a_1+c_1)+(2a_3+b_3+c_3)=2a+b+c$.\qedhere
\end{proof}

The notation $\{x, y, z\}$ stands for a candidate partition such that, before the weighing, the number of candidates is $x+y+z$, and, after the weighing, the numbers of candidates are $x$, $y$, and $z$ respectively, when left down, when right down, and when balanced.
Hence the above general weighing has the candidate partition $\{ (a_1+b_1)+(a_2+c_2), 
(a_2+b_2)+(a_1+c_1), (2a_3+b_3+c_3) \}$.

\begin{lemma}\label{lem2}
In any minimum solution of P[$n$], the number of candidates is at most $3^r$ before the weighing, where $r$ is the maximum number of remaining weighings. After the weighing, the number of candidates is at most $3^{r-1}$.  In the case of the initial weighing, the number of candidates is at most $3^k-3$ before the weighing, where $k$ is the maximum number of remaining weighings.
\end{lemma}

\begin{proof}
After the final weighing of any minimum solution, the number of candidates is at most $1$. Otherwise, it is not a solution. From Lemma \ref{lem1}, the number of candidates before the final weighing is at most $3$. By using Lemma \ref{lem1} inductively on the number of maximum remaining weighings, the number of candidates is at most $3^r$ before the weighing, where $r$ is the maximum number of remaining weighings. In the case of the initial weighing of the placement [$x, y, z$], conditions $n=x+y+z$, $2n \le 3^k$, $x=y>0$, $2x$ is even, and $3^{k-1}$ is odd, imply $2x\le 3^{k-1}-1$, $2y\le 3^{k-1}-1$, and $2z\le 3^{k-1}-1$. Hence $2n=2x+2y+2z\le 3^k-3$.
\end{proof}

\begin{lemma}\label{lem3}
A solution S is a minimum solution of P[$n$] ($n\ge 3$)
if and only if S gives integer solutions of all the following integer inequalities from the initial weighing to the final weighing according to each weighing result.

\begin{enumerate}[label=\arabic*)]
\item Initial unclassified weighing for $n$ ($n \ge 3$)

Let $k$ be the smallest integer $i$ such that $2n\le 3^i-3$.\par
The initial unclassified weighing for $n$ gives integers $x\ge 0$, $y\ge 0$, and $z\ge 0$ such that $3^{k-1}-3<2n\le 3^k-3$, $n=x+y+z$, $x=y>0$, $x+y\le 3^{k-1}$, and $2z\le 3^{k-1}$.\par
\hspace{5pt} If left down, then the next weighing is classified weighing for $(x, y)$.\par
The notation $(x, y)$ stands for $x$ heavy coin candidates and $y$ light coin candidates.\par
\hspace{5pt} If right down, then the next weighing is classified weighing for $(y, x)$.\par
\hspace{5pt} If balanced, then the next weighing is later unclassified weighing for $z$.

\item Later unclassified weighing for $m$ ($0<m<n$)

Let $t$ be the smallest integer $i$ such that $2m\le 3^i$.\par
   The $j$-th ($1<j\le k$) unclassified weighing for $m$
   gives integers $x\ge 0$, $y\ge 0$, $z\ge 0$, $\alpha \ge 0$, and $\beta \ge 0$ such that $3^{t-1}<2m\le3^t$,
   $m=x+y+z$, $x+y \le 3^{t-1}$, $2z\le 3^{t-1}$, $n - m \ge \alpha + \beta$, $x+\alpha=y+\beta>0$, and $x+y>0$.\par
\hspace{5pt}  If left down, then the next weighing is classified weighing for $(x, y)$ if $x+y>1$, the left side coin is heavy if $(x, y) = (1, 0)$, and the right side coin is light if $(x, y) = (0, 1)$. \par
\hspace{5pt}  If right down, then the next weighing is classified weighing for $(y, x)$ if $y+x>1$, the right side coin is heavy if $(y, x)=(1, 0)$, and the left side coin is light if $(y, x) = (0, 1)$.\par
\hspace{5pt}  If balanced, then the next weighing is later unclassified weighing for $z$.

\item Classified weighing for $(x,y)$ ($x+y>1$)

Let $t$ be the smallest integer $i$ such that $x+y \le 3^i$.\par
   The $j$-th ($1<j\le k$) classified weighing for $(x, y)$
   gives integers $x_1\ge 0$, $x_2\ge 0$, $x_3\ge 0$, $y_1\ge 0$, $y_2\ge 0$, $y_3\ge 0$, $\alpha\ge 0$, and $\beta\ge 0$ such that $3^{t-1}<x+y\le 3^t$, $x=x_1+x_2+x_3$, $y=y_1+y_2+y_3$, $x_1+y_2\le 3^{t-1}$, $x_2+y_1\le 3^{t-1}$, $x_3+y_3\le 3^{t-1}$,
 $n-(x+y)\ge \alpha+\beta$, $x_1+y_1+\alpha=x_2+y_2+\beta > 0$, and $x_1+y_1+x_2+y_2>0$.\par 
\hspace{5pt}  If left down, then the next weighing is classified weighing for $(x_1, y_2)$ if $x_1+y_2>1$, the left side coin is heavy if $(x_1, y_2) = (1, 0)$, and the right side coin is light if $(x_1, y_2) = (0, 1)$.\par
\hspace{5pt}  If right down, then the next weighing is classified weighing for $(x_2, y_1)$ if $x_2+y_1>1$, the right side coin is heavy if $(x_2, y_1) = (1, 0)$, and the left side coin is light if $(x_2, y_1) = (0, 1)$.\par
\hspace{5pt}  If balanced, then the next weighing is classified weighing for $(x_3, y_3)$ if $x_3+y_3>1$, the outside coin is heavy if $(x_3, y_3) = (1, 0)$, and the outside coin is light if $(x_3, y_3) = (0, 1)$.
\end{enumerate}  
\end{lemma}

\begin{proof}
(Only if part) For each weighing, the number of candidates must be bounded by Lemma \ref{lem2}. Numbers $n-m$ and $n-(x+y)$ ate respectively the maximum numbers of identified genuine coins available in non-initial weighings. Equal positive numbers of coins must be placed on the left and right sides. At least one candidate coin must be placed on the one side of the left and right sides. (If part) If we have integer solutions of all integer inequalities, then, from the initial weighing to the final weighing, we have placements [$x, y, z$], [$x+\alpha, y+\beta, z$], and [$x_1+y_1+\alpha, x_2+y_2+\beta, x_3+y_3$] respectively in the initial unclassified weighing, later unclassified weighings, and classified weighings. The number of candidates is strictly decreasing from the initial value $2n$ (before the first weighing) to the final value $1$ (after the final weighing) according to each weighing result.
\end{proof}

\begin{definition*}
~\par\noindent
The notation $(a, b, c)$ stands for a nonnegative partition of an integer $m$ or candidates $(x, y)$ such that $a+b+c=m$ or $a+b+c=(x, y)$, $a$ coins on the left side, $b$ coins on the right side, and $c$ coins on the outside.\par~\par

\noindent
Ordinary Partition($m$) :\par\noindent
For $j\ge 0$ case $m=3j : (j, j, j)$ case $m=3j+1 : (j, j, j+1)$ case $m=3j+2 : (j+1, j+1, j)$.\par~\par

\noindent
Standard Partition($m$) :\par\noindent
case $m = 0 : (0, 0, 0)$ case $m = 1 : (0, 0, 1)$ case $m = 2 : (1, 1, 0)$.
For $j\ge 1$ case $m = 3j : (j, j, j)$ case $m = 3j + 1 : (j + 1, j + 1, j - 1)$ case $m = 3j + 2 : (j + 1, j + 1, j)$.\par~\par

\noindent
Special Partition($m$) :\par\noindent
For $j\ge 0$ case $m=3j : (j, j, j)$  case $m=3j+1 : (j+1, j, j)$  case $m=3j+2 : (j+1, j+1, j)$.
When $m=3j+1$, we also place one identified genuine coin on the right side.\par~\par

\noindent
Pair Partition ($(x, y), 3^{t-1}$) :\par\noindent
case $(x, y) = (1, 1) : ((1, 0), (0, 0), (0, 1))$.
Here $(0, 0)$ stands for placement of one identified genuine coin on the right side.\par\noindent
case $x\ge 2$ or $y\ge 2$ :
Standard Partition($x$) = $(x_1, x_2, x_3)$ and Standard Partition($y$) = $(y_1, y_2, y_3)$.
If $x_1 + y_1\le 3^{t-1}$ then $((x_1, y_1), (x_2, y_2), (x_3, y_3))$ else
$((x_1, 3^{t-1}-x_1), (x_2, 3^{t-1}-x_2), (x_3, y_3 + (x_1 + y_1-3^{t-1}) + (x_2 + y_2-3^{t-1})))$.
\end{definition*}

\begin{lemma}\label{lem4}
For P[$n$] ($n\ge 3$), at least one set of integer solutions exists for the integer inequalities of any unclassified or classified weighings using at most one identified genuine coin.
\end{lemma}

\begin{proof}~\par

\begin{enumerate}[label=\arabic*)]
\item Integers $x\ge 0$, $y\ge 0$, and $z\ge 0$ such that $n\ge 3$, $3^{k-1}-3<2n\le 3^k-3$, $n=x+y+z, x=y>0$, $x+y\le 3^{k-1}$, and $2z\le 3^{k-1}$.

Integer solutions can be obtained by Ordinary Partition or Standard Partition.
If $3^{k-1}-3<2n\le 3^k-3$, then these partitions give,
when $m=3j$, $3j+1$, and $3j+2$, respectively $(j, j, j)$, $(j, j, j+1)$ or $(j+1, j+1, j-1)$, and $(j+1, j+1, j)$.\par
The numbers of candidates satisfy the bound condition ($j\ge 1$) as follows and also $x=y>0$.\par
When $n=3j$,  $6j\le 3^k-3$ implies $2j\le 3^{k-1}-1\le 3^{k-1}$.\par
When $n=3j+1$, $6j+2\le 3^k-3$ implies $2j-2\le 2j\le 2j+2\le 3^{k-1}+\frac{1}{3}$. Hence $2j+2\le 3^{k-1}$.\par
When $n=3j+2$, $6j+4\le 3^k-3$ implies $2j\le 2j+2\le 3^{k-1}-\frac{1}{3}\le 3^{k-1}$.

\item Integers $x\ge 0$, $y\ge 0$, $z\ge 0$, $\alpha\ge 0$, and $\beta\ge 0$ such that $0<m<n$, $3^{t-1}<2m\le 3^t$, $m=x+y+z$, $x+y\le 3^{t-1}$, $2z\le 3^{t-1}$, $n-m\ge \alpha+\beta$, $x+\alpha=y+\beta>0$, and $x+y>0$.

If $3^{t-1}<2m\le 3^t-3$ and ($m\ge 3$ or $m=2$), then integer solutions can be obtained by Ordinary Partition or Standard Partition as in the above case 1), where $\alpha=\beta=0$. If $3^t-3<2m=3^t-1\le 3^t$ ($t\ge 1$), then integer solutions can be obtained by Special Partition and the use of one identified genuine coin, where $\alpha=0$ and $\beta=1$. Notice that, after the balanced first weighing [$x, x, z$], at least one ($2x>0$) identified genuine coin is available.\par 
When $m=\frac{3^t-1}{2}=\frac{3^t-3}{2}+1$, the integer $3^t-3$ is a multiple of $6$. Hence $m=3j+1$ for some nonnegative integer $j$. We use the Special Partition placement $[\frac{3^{t-1}-1}{2}+1, \frac{3^{t-1}-1}{2}, \frac{3^{t-1}-1}{2}]$, where $\frac{3^{t-1}-1}{2}+1>0$, with one identified genuine coin on the right side. This placement satisfies all the inequalities $x+y\le 3^{t-1}$, $2z\le 3^{t-1}$, $n-m\ge 1$, $x=y+1>0$, and $x+y>0$. 

Based on the above, another solution, which may be the simplest, is to use Special Partition with one identified genuine coin
always for this weighing. 

\item Integers $x_1\ge 0$, $x_2\ge 0$, $x_3\ge 0$, $y_1\ge 0$, $y_2\ge 0$, $y_3\ge 0$, $\alpha \ge 0$, and $\beta\ge 0$ such that $x+y>1$, $3^{t-1}<x+y\le 3^t$, $x=x_1+x_2+x_3$, $y=y_1+y_2+y_3$, $x_1+y_2\le 3^{t-1}$, $x_2+y_1\le 3^{t-1}$, $x_3+y_3\le 3^{t-1}$, $n-(x+y)\ge\alpha +\beta$, $x_1+y_1+\alpha =x_2+y_2+\beta >0$, and $x_1+y_1+x_2+y_2 >0$.
Integer solutions can be obtained by Pair Partition as follows.\par

Case $(x,y)$ = $(1,1)$, where $\alpha =0$ and $\beta=1$.\par
If we have the classified weighing for $(x,y)$ = $(1,1)$, then $n\ge 3$ implies $n-(1+1)\ge 1$. Hence one identified genuine coin is available. We have integer solutions $x=(1, 0, 0)$, $y=(0, 0, 1)$, $\alpha =0$, and $\beta =1$ satisfying integer inequalities.\par

Case $x\ge 2$ or $y\ge 2$, where $\alpha =\beta =0$.\par
Integer inequalities are satisfied as follows. 
\begin{enumerate}[label=(\arabic*)]
\item If $x\ge 2$ and ($y\ge 2$ or $y=0$), then $x_1 = x_2 \ge x_3$ and $y_1 = y_2\ge y_3$. Hence
$x_1+y_2 = x_1+y_1$ and $x_2+y_1 = x_2+y_2$. If $x_1+y_1\le 3^{t-1}$ then $x_2+y_2\le 3^{t-1}$ and $x_3 + y_3\le 3^{t-1}$. If $x_1 + y_1 > 3^{t-1}$ then $x_1 + 3^{t-1}-x_1 =3^{t-1}$, $x_2 + 3^{t-1}-x_2 = 3^{t-1}$, and $x_3 + y_3 + (x_1 + y_1-3^{t-1}) + (x_2 + y_2-3^{t-1}) =x + y-2 \times 3^{t-1}\le 3^{t-1}$. We also have $x_1+y_1>0$.
\item If $x\ge 2$ and $y = 1$, then the bound conditions are satisfied for $j\ge 1$ as follows. We also have $x_1+y_1>0$.\par
case $x = 2$ and $y = 1$ : $(2, 1)=((1, 0), (1, 0), (0, 1))$.\par
case $x = 3j$ and $y = 1$ : $3j + 1\le 3^t$ implies $j + 1\le 3^{t-1} + \frac{2}{3}$ and $j + 1 \le 3^{t-1}$.\par
case $x = 3j + 1$ and $y = 1$ : $3j + 2\le 3^t$ implies $j + 1\le 3^{t-1}+ \frac{1}{3}$ and $j + 1 \le 3^{t-1}$.\par
case $x = 3j + 2$ and $y = 1$ : $3j + 3\le 3^t$ implies $j + 1\le 3^{t-1}$.\par
The case $y\ge 2$ follows similarly by symmetry.\qedhere
\end{enumerate}
\end{enumerate}
\end{proof}

In brief, the use of Ordinary Partition or Standard Partition
for the initial unclassified weighing, Special Partition for 
later unclassified weighings, and
Pair Partition for classified weighings,
is a minimum solution using at most one identified genuine coin.

\section{Candidate comparison methods}\label{CandidateComparisonMethods}

We show candidate comparison methods are not sufficient
for the construction of minimum solutions.
\begin{lemma}\label{lem5}~\par
\begin{enumerate}[label=\arabic*)]
\item Later unclassified weighings for $m=\frac{3^t-1}{2}$ for $t\ge 1$ have no integer solutions without using any identified genuine coin.
\item Classified weighings for $(1, 1)$ have no integer solutions without using any identified genuine coin.
\end{enumerate}
\end{lemma}

\begin{proof}~\par
\begin{enumerate}[label=\arabic*)]
\item The first weighing for $n=\frac{3^k-3}{2}$ for $k\ge 2$ has only one candidate partition \{$3^{k-1}-1, 3^{k-1}-1, 3^{k-1}-1$\}. After the balanced first weighing, the second weighing has only one candidate partition \{$3^{k-2}, 3^{k-2}, 3^{k-2}-1$\}. 
Without using any identified genuine coin, no integer solutions $x$ and $z$ exist for the second weighing such that $2m=3^t-1$, $x\ge 0$, $z\ge 0$, $m=x+x+z$, $x>0$, $2x\le 3^{t-1}$, and $2z\le 3^{t-1}$. If integer solutions exist, then $2x\le 3^{t-1}-1$ and $2z\le 3^{t-1}-1$ imply $2m=2x+2x+2z\le 3^t-3 < 3^t-1$. Contradiction.
Notice that, after the balanced first weighing, no-solution situations
of candidate partitions \{$3^{k-2}, 3^{k-2}, 3^{k-2}-1$\}, $\cdots$, \{$1,1,0$\} may continue as long as balanced weighing results continue.
\item The first weighing for $n=3$ has only one candidate partition \{$2, 2, 2$\} and only one placement [$1, 1, 1$]. After the non-balanced first weighing, the second weighing is for $(1, 1)$.
 Without using any identified genuine coin, where $\alpha=\beta=0$, no integers $x_1, x_2, x_3, y_1, y_2$, and $y_3$ exist for the second weighing such that $x_1\ge 0$, $x_2\ge 0$, $x_3\ge 0$, $y_1\ge 0$, $y_2\ge 0$, $y_3\ge 0$, $1=x_1+x_2+x_3$, $1=y_1+y_2 +y_3$, $x_1+y_1=x_2+y_2>0$, $x_1+y_1+x_2+y_2>0$, $x_1+y_2\le 1$, $x_2+y_1\le 1$, and $x_3+y_3\le 1$. If $x_1=1$, then $x_2=0$, $y_2=0$, and $0<x_2+y_2=0$. If $x_1=0$, then $y_1=1>0$, $y_2=0$, $x_2=0$, and $0<x_2+y_2=0$. Contradiction.\qedhere
\end{enumerate}
\end{proof}

\begin{theorem}\label{theorem1}
Minimum solutions of the counterfeit coin problems cannot be obtained by candidate comparison methods.
\end{theorem}

\begin{proof}
From Lemma \ref{lem5}.
\end{proof}

From Lemma \ref{lem3} and \ref{lem4}, one method for deriving general minimum solutions of P[$n$] is as follows.\par~\par

\begin{method}
Any selection of integer solutions of the integer inequalities for P[$n$] sequentially from the initial weighing to the final weighing according to each weighing result is a minimum solution of P[$n$].\qed
\end{method}

Hence any set of integer solutions of the integer inequalities of the initial unclassified weighing for P[$n$] is the first weighing of some minimum solution of P[$n$].

If we focus on non-increasing type of integer solutions of Lemma \ref{lem3}, namely, 
solutions $x\ge y$ in later unclassified weighings and $(x_1+y_1)\ge (x_2+y_2)$ in
classified weighings, then conditions with $\alpha$ and $\beta$ become $x\ge y$, $x-y\le n-m$, and $(x_1+y_1)\ge (x_2+y_2), (x_1+y_1)-(x_2+y_2)\le n-(x+y)$ respectively without $\alpha$ or $\beta$. 

\section{Concluding remarks}\label{ConcludingRemarks}

Using the integer inequality approach we have shown the nonexistence of candidate comparison methods for minimum solutions of the counterfeit coin problems. 
The use of one identified genuine coin is sufficient to construct at least one minimum solution.
We have also shown a method for deriving general minimum solutions of the counterfeit coin problems.

% 参考文献（BibTeXを使う場合）
\bibliographystyle{plain}
\bibliography{coin-refs} % アップロード時は生成された .bbl ファイルを含める

\end{document}